\documentclass[11pt]{article}

\usepackage[T1]{fontenc}
\usepackage{amsmath,amssymb,amsthm}

\theoremstyle{plain}
\newtheorem{theorem}{Theorem}[section]
\newtheorem{lemma}[theorem]{Lemma}
\newtheorem{corollary}[theorem]{Corollary}

\theoremstyle{remark}
\newtheorem{remark}[theorem]{Remark}

\usepackage{graphicx}
\usepackage[margin=1in]{geometry}
\usepackage{microtype}
\usepackage{tabularx}
\usepackage{array}
\usepackage[table]{xcolor}
\definecolor{babyblue}{HTML}{5194C4}
\usepackage[
    pdfstartview=FitH,
    pdfpagemode=UseNone,
    colorlinks=true,
    linkcolor=babyblue,
    citecolor=babyblue,
    urlcolor=babyblue
]{hyperref}
\usepackage{xurl}
\title{Nearly Optimal Negation Bounds for \\ Monotone Boolean Functions}
\author{
    Gülce Kardeş \\
    \normalsize Department of Computer Science, University of Colorado Boulder  \\
    \normalsize Santa Fe Institute \\
    \normalsize\texttt{gulce.kardes@colorado.edu}
}
\date{November 27, 2026}

\begin{document}

\maketitle

\begin{abstract}
We study the size complexity of Boolean circuits with a limited
number of negations. We resolve a question of Jukna (2004) by constructing
an explicit single-output monotone family in $\mathsf{P}$ such that
every polynomial-size circuit family computing it requires at least
$\log n-O(\log\log n)$ NOT gates for all sufficiently large $n$.
We prove a similar lower bound for an explicit monotone
$\mathsf{NP}$-complete family and use a monotone projection to extend
the known superpolynomial size lower bound for CLIQUE to circuits
with more NOT gates than previously established. We also show that for every fixed integer $c\ge 1$, every monotone
family in $\mathsf{P/poly}$ admits polynomial-size circuits with at most
$\mathrm{Fisch}(n)-c$ NOT gates for all sufficiently large $n$, where
$\mathrm{Fisch}(n)=\lceil\log_2(n+1)\rceil$ is Fischer's bound.

Lastly, we construct a nonmonotone single-output $\mathsf{NP}$-complete
family with an exponential size lower bound at
$\mathrm{Fisch}(n)-2$ NOT gates for all sufficiently large $n$, and show that at $\mathrm{Fisch}(n)-1$ NOT gates, the existence of a superpolynomial
size lower bound for a single-output family in $\mathsf{NP}$ would already imply $\mathsf{NP}\nsubseteq\mathsf{P/poly}$.
\end{abstract}
\section{Introduction}

How many NOT gates does a polynomial-size Boolean circuit need
to compute a monotone function efficiently? A monotone function can always be computed without NOT gates if circuit
size is unrestricted. Yet negations can dramatically reduce circuit
size: bipartite perfect matching, for example, is computable in
polynomial time but requires superpolynomial-size monotone circuits
\cite{Razborov1985, CavalarEtAl2026Matching, Rao2026}. We are interested in understanding how many NOT gates are \textit{required} to
obtain that reduction in size.

Throughout, all logarithms are base $2$, and $n$ denotes the
number of input bits. By Fischer's Theorem,
every language in $\mathsf{P/poly}$ can be decided by
polynomial-size circuits using at most
$\mathrm{Fisch}(n)=\lceil\log(n+1)\rceil$ NOT gates \cite{Fischer1975}. We refer to $\mathrm{Fisch}(n)$ as Fischer's bound and use
this throughout, as we are interested not only
in asymptotic negation bounds but also in precise additive
improvements over $\mathrm{Fisch}(n)$.

\paragraph{Negation lower bounds for functions in $\mathsf{P}$.}  Jukna exhibited explicit multi-output monotone functions
for which every polynomial-size circuit requires
\(\log n-O(\log\log n)\) NOT gates, and asked \cite{Jukna2004Negations,Jukna2012}:
\begin{quote}

\emph{Does there exist an explicit single-output monotone Boolean
function on \(n\) variables that requires \(\Omega(\log n)\) NOT
gates in every polynomial-size circuit?} 
\end{quote} 

In this note, we answer affirmatively. Thus, even a polynomial-time computable monotone single-output function
can require nearly the maximum number of negations stated in Fischer's Theorem for efficient computation.
\begin{theorem}
\label{thm:intro-single-output}
For every fixed $\varepsilon>0$, there is an explicit family of
single-output monotone Boolean functions in $\mathsf{P}$ such that
every polynomial-size circuit family computing it uses at least
$    \log n-(4+\varepsilon)\log\log n
$
NOT gates for all sufficiently large $n$.
\end{theorem}

An important technical ingredient underlying this and several subsequent results is a new recursive-majority construction which allows us to translate monotone circuit size lower bounds into size lower bounds for circuits with a limited number of NOT gates.

\paragraph{Negation lower bounds for $\mathsf{NP}$-complete
functions.} Exhibiting a language
in $\mathsf{NP}$ that cannot be decided by polynomial-size circuits
with $\mathrm{Fisch}(n)$ NOT gates would separate $\mathsf{NP}$ from
$\mathsf{P/poly}$. Our second contribution concerns the
 negation-limited circuit
complexity of $\mathsf{NP}$-complete problems.

Understanding how far classical monotone circuit lower bounds
can be extended to circuits allowing a limited number of
negations has been the subject of several works
\cite{NishinoTanaka1995,AmanoMaruoka2004,AmanoMaruoka2005,
Rossman2015}.
\cite{AmanoMaruoka2005}
established a superpolynomial size lower bound for
$\mathrm{CLIQUE}$ even when circuits are allowed
$\lfloor (1/6)\log_2\log_2 m\rfloor$ NOT gates, where $m$
is the number of vertices of the input graph.
A decade later, Rossman \cite{Rossman2015} provided through correlation bounds an
explicit monotone function that cannot be computed by
polynomial-size circuits of depth $O(\log n)$ using at most
$(1/2-\varepsilon)\log n$ NOT gates, for any fixed
$\varepsilon>0$. Rossman's hard function has monotone polynomial-size circuits when the logarithmic-depth restriction is relaxed. 

Here, we provide an explicit single-output monotone
$\mathsf{NP}$-complete family for which any polynomial-size
circuit must use at least
$\log n \,\text{--}\,O(\log\log n)$ NOT gates. We also obtain a lower bound for $\mathrm{CLIQUE}$ itself:
using a monotone projection, we show that, for every fixed
$\varepsilon>0$, polynomial-size circuits detecting a clique
of size $\lceil m/2\rceil$ in an $m$-vertex graph require at least
$
    \log m-(4+\varepsilon)\log\log m
$
NOT gates for sufficiently large $m$. 

\begin{table}[htbp]
\centering
\small
\renewcommand{\arraystretch}{1.3}
\setlength{\tabcolsep}{4pt}

\begin{tabularx}{\linewidth}{
    @{}
    >{\raggedright\arraybackslash}p{0.17\linewidth}
    c
    >{\raggedright\arraybackslash}X
    >{\raggedright\arraybackslash}p{0.22\linewidth}
    >{\raggedright\arraybackslash}X
    @{}}
\hline
\textbf{Result} &
\textbf{Outputs} &
\textbf{Explicit function} &
\textbf{NOT-gates used} &
\textbf{Size lower bound} \\
\hline

Tanaka--Nishino \cite{TanakaNishino1996}
  & 1
  & Nonmonotone
  & $\mathrm{Fisch}(n)-2$
  & $2^{\Omega(n^{1/6-o(1)})}$\textsuperscript{a}. \\

Sung--Tanaka \cite{SungTanaka2002}
  & 2
  & Nonmonotone
  & $\mathrm{Fisch}(n)-1$
  & $2^{\Omega(n^{1/6-o(1)})}$\textsuperscript{a}. \\

Jukna \cite{Jukna2004Negations}
  & Multiple
  & Monotone in $\mathsf{P/poly}$
  & $\log n-7\log\log n-O(1)$
  & $2^{\Omega((\log n)^{7/6})}$. \\

Amano--Maruoka \cite{AmanoMaruoka2005}
  & 1
  & $\mathrm{CLIQUE}$
  & $\lfloor\tfrac16\log\log m\rfloor$
  & $2^{\Omega((\log m)^{\sqrt{\log m}})}$\textsuperscript{b}. \\

Rossman \cite{Rossman2015}
  & 1
  & Monotone
  & $(\tfrac12-\varepsilon)\log n$
  & Uniform agreement at most $\tfrac12+o(1)$ for
    $\mathsf{NC}^1$ circuits. \\

\textbf{This work}
  & 1
  & Monotone in $\mathsf{P}$
  & $\log n-(4+\varepsilon)\log\log n$
  & $2^{\Omega((\log n)^{1+\varepsilon/4})}$. \\

\textbf{This work}
  & 1
  & Monotone $\mathsf{NP}$-complete
  & $\log n-(2+o(1))\log\log n$
  & $2^{\Omega((\log n)(\log\log n)^{\varepsilon/2})}$ \\

\hline
\end{tabularx}

\par\smallskip
\begin{minipage}{\linewidth}
\footnotesize
\textsuperscript{a} When $n+1$ is a power of two.\\
\textsuperscript{b} For clique size
$k\approx(\log m)^{3\sqrt{\log m}}$.
\end{minipage}
\label{tab:negation-bounds}
\end{table}
In addition, at the original clique threshold studied by
Amano and Maruoka \cite{AmanoMaruoka2005}, we improve the superpolynomial size
lower bound to circuits with
$\widetilde \Theta(\sqrt{\log m})$
 NOT gates, improving
upon their bound of $\lfloor\tfrac16\log\log m\rfloor$. This answers a question of theirs posed
in the concluding remarks of their paper
\cite[Section~6]{AmanoMaruoka2005}.
(Table~\ref{tab:negation-bounds}  summarizes selected results in the literature alongside our contributions on this question.)

\begin{theorem}
\label{thm:intro-np-complete}
\leavevmode
\begin{enumerate}
    \renewcommand{\labelenumi}{(\roman{enumi})}
    \item There is an explicit single-output monotone Boolean
    function family defining an $\mathsf{NP}$-complete language
    such that every polynomial-size circuit family computing
    it uses at least
    $\log n-(2+o(1))\log\log n$
    NOT gates for all sufficiently large $n$.

    \item Every polynomial-size circuit
    family deciding whether an $m$-vertex graph contains a clique of size
    $\lceil m/2\rceil$ uses at least
    $
        \log m-(4+\varepsilon)\log\log m
$
    NOT gates for all sufficiently large $m$.

    \item At 
    $k=\lfloor(\log m)^{3\sqrt{\log m}}\rfloor$, every polynomial-size
    circuit family deciding whether an $m$-vertex graph contains a clique
    of size $k$ uses $\Omega(\sqrt{\log m}\,\log\log m)$ NOT gates for
    all sufficiently large $m$.
\end{enumerate}
\end{theorem}

\paragraph{An improved negation upper bound for monotone functions.} Having obtained lower bounds within an additive $O(\log\log n)$
term of Fischer's bound, we ask how much further
these bounds can be pushed. In particular, how close can a monotone function with
polynomial-size circuits come to that bound?

\begin{theorem}
\label{thm:intro-monotone-upper}
For every fixed integer $c\geq 1$, every monotone Boolean function
family in $\mathsf{P/poly}$ has polynomial-size circuits using at most
$\lceil\log n\rceil-c$ NOT gates for all sufficiently large input
lengths $n$.
\end{theorem}

Hence a superpolynomial size lower bound for a monotone
function family in $\mathsf{NP}$ at any fixed additive distance below
Fischer's bound would imply $\mathsf{NP}\nsubseteq\mathsf{P/poly}$.

\paragraph{A threshold below Fischer's bound.} The preceding result naturally raises the question of what
happens near Fischer's bound when we drop the assumption of
monotonicity. How close can we get to $\mathrm{Fisch}(n)$ while still proving
superpolynomial size lower bounds for functions that are
computable with the allowed number of NOT gates?
\begin{theorem}
\label{thm:intro-fischer-threshold}
\leavevmode
\begin{enumerate}
    \renewcommand{\labelenumi}{(\roman{enumi})}
    \item There is an explicit single-output Boolean function family
    $(F_n)$ defining an $\mathsf{NP}$-complete language such that, for
    every sufficiently large $n$, the minimum
    number of NOT gates needed to compute $F_n$ is
    $\mathrm{Fisch}(n)-2$. Furthermore, every circuit computing $(F_n)$ using only $\mathrm{Fisch}(n)-2$ gates has size at least $2^{\widetilde{\Omega}(n^{1/4})}$.

    \item The statement $\mathsf{NP}\nsubseteq\mathsf{P/poly}$ is
equivalent to the existence of a single-output Boolean function
family in $\mathsf{NP}$ whose circuit complexity with at most
$\mathrm{Fisch}(n)-1$ NOT gates is finite at every input length but not polynomially bounded. This gives a strengthening of the complexity-theoretic consequence of Fischer's
Theorem: superpolynomial circuit size lower bounds
for single-output $\mathsf{NP}$ families at
$\mathrm{Fisch}(n)-1$ NOT gates
$\iff \mathsf{NP}\nsubseteq\mathsf{P/poly}$.
\end{enumerate}
\end{theorem}

\paragraph{Notation.}
We write $[n]=\{1,\ldots,n\}$.
For $x\in\{0,1\}^n$, we use $x_i$ for its $i$th
coordinate and $|x|$ for its Hamming weight.
For $x,y\in\{0,1\}^n$, we write $x\leq y$ if
$x_i\leq y_i$ for every $i\in[n]$.
We write $\mathbf{1}[\cdot]$ for the indicator function
and $\operatorname{Thr}_t(x)=\mathbf{1}[|x|\geq t]$
for the threshold function.

Let $L_{\leq r}(f)$ denote the minimum size of a Boolean
circuit over $\{\wedge,\vee,\neg\}$ computing $f$ with
at most $r$ NOT gates.
We impose no restriction on circuit depth.

We denote by $\mathrm{CLIQUE}_{w,k}$ the Boolean function
on $\binom{w}{2}$ input bits accepting graphs on $w$
vertices containing a clique of size at least $k$.
We write
$H_w=\mathrm{CLIQUE}_{w,\lceil w/2\rceil}$
for the HALF-CLIQUE function.

An increasing chain is a sequence
$x^{(0)}<x^{(1)}<\cdots<x^{(\ell)}$.
A decrease of $f$ along such a chain is an index $i$
for which $f(x^{(i)})=1$ and $f(x^{(i+1)})=0$.
We denote by $d(f)$ the maximum number of decreases
of $f$ along an increasing chain and by $I(f)$ the
minimum number of NOT gates needed to compute $f$,
without any restriction on circuit size.

\paragraph{Organization.}
In Section~\ref{sec:single-output}, we introduce our
recursive-majority construction and use it to resolve
Jukna's question on single-output monotone functions.
In Section~\ref{sec:np-complete}, we adapt the construction
to obtain a monotone $\mathsf{NP}$-complete family with a
similar negation lower bound. In Section~\ref{sec:clique}, we establish a superpolynomial
size lower bound for HALF-CLIQUE with nearly $\log m$
NOT gates.\footnote{The additive $O(1)$ terms appearing in our negation bounds arise from rounding and constant-factor
overheads and are modest in magnitude.}
In Section~\ref{sec:monotone-negation-upper}, we establish
an improved negation upper bound for monotone functions
in $\mathsf{P/poly}$.
Finally, in Section~\ref{sec:fischer-threshold}, we establish
an exponential size lower bound two NOT gates below
Fischer's bound and show that improving this by even one gate
would separate $\mathsf{NP}$ from $\mathsf{P/poly}$.

\section{A single-output construction}
\label{sec:single-output}

Let $h:\{0,1\}^{m}\to\{0,1\}$ be a nonconstant
monotone function and write
$
\operatorname{Maj}_3(a,b,c)
=(a\wedge b)\vee(a\wedge c)\vee(b\wedge c)
$. Define \(T_0=h\), and, on pairwise disjoint input
blocks \(X,Y,Z\), define
\begin{equation}\label{eq:recursion}
 T_{j+1}(X,Y,Z)
 =\operatorname{Maj}_3\bigl(T_j(X),T_j(Y),h(Z)\bigr).
\end{equation}
At each stage there are two independent copies of the entire
previous function and one fresh copy of \(h\). For example,
\[
\begin{aligned}
T_1(A_1,A_2,A_3)
 &=\operatorname{Maj}_3\bigl(h(A_1),h(A_2),h(A_3)\bigr),\\
T_2(A_1,\ldots,A_7)
 &=\operatorname{Maj}_3\bigl(
       T_1(A_1,A_2,A_3),
       T_1(A_4,A_5,A_6),
       h(A_7)
    \bigr).
\end{aligned}
\]
Each $T_j$ has a single output and consists of $b_j$
copies of $h$ on disjoint input blocks, where
\[
b_0=1,\,\, b_{j+1}=2b_j+1,
\,\,\text{and hence}\,\, b_j=2^{j+1}-1.
\]

\begin{lemma}\label{lem:amplification}
Let \(h\) be a nonconstant monotone function and define
\(T_j\) by Equation \eqref{eq:recursion}.
Then, for every \(j\geq 0\),
$$
    L_{\leq j}(T_j)\geq L_{\leq 0}(h).
$$
\end{lemma}

\begin{proof}
Put \(S=L_{\leq 0}(h)\).
The case \(j=0\) follows from \(T_0=h\).
Suppose the claim holds for \(j\), and let \(C\) be a
circuit of size less than \(S\) computing
\(T_{j+1}\) with at most \(j+1\) NOT gates. If \(C\) has no NOT gate,
fixing \(X=\mathbf{1}\) and \(Y=\mathbf{0}\) leaves
\(\operatorname{Maj}_3(1,0,h(Z))=h(Z)\), contradicting the definition of
\(S\).

Otherwise, select the first NOT gate in a topological ordering of
\(C\), and let \(g(X,Y,Z)\) be the function at its input. The part of
\(C\) computing \(g\) has no NOT gates, so \(g\) is monotone and has a
monotone circuit of size less than \(S\). In particular,
$
                         q(Z):=g(\mathbf{1},\mathbf{0},Z)
$
cannot equal \(h(Z)\), for such an equality would give a monotone circuit
for \(h\) of size less than \(S\). Choose \(z\) with \(q(z)\ne h(z)\).

If \(q(z)=1\) and \(h(z)=0\), fix \(X=\mathbf{1}\) and \(Z=z\), leaving
\(Y\) unrestricted. Monotonicity gives
$
       g(\mathbf{1},Y,z)\geq g(\mathbf{1},\mathbf{0},z)=1.
$
Hence the first NOT gate becomes a constant, whereas the function
computed by \(C\) becomes
$\operatorname{Maj}_3(1,T_j(Y),0)=T_j(Y).
$
If \(q(z)=0\) and \(h(z)=1\), instead fix \(Y=\mathbf{0}\) and \(Z=z\),
leaving \(X\) unrestricted. Now monotonicity gives
$
g(X,\mathbf{0},z)\leq g(\mathbf{1},\mathbf{0},z)=0,
$
and the function computed by \(C\) becomes
\(\operatorname{Maj}_3(T_j(X),0,1)=T_j(X)\).

In either case replacing the now-constant NOT gate by its constant
value results in a circuit of size less than \(S\), with at most $j$ NOT gates which contradicts the induction hypothesis.
\end{proof}

We now instantiate the construction with the bipartite
perfect matching function.
For \(k\geq 1\), let
$
h_k:\{0,1\}^{k\times k}\rightarrow\{0,1\}
$
output \(1\) precisely when its input matrix is the adjacency matrix of
a bipartite graph with a perfect matching. Each use of \(h_k\) below receives a
separate input matrix. We will use Corollary~2 of \cite{Rao2026} which states that
\begin{equation}\label{eq:matching-seed}
    L_{\leq 0}(h_k)\geq 2^{c\sqrt{k}}.
\end{equation} for some
constant \(c>0\) and all sufficiently large \(k\).

\begin{remark}
Here we provide some more intuition for this construction. The important task here involves exploiting the monotone circuit hardness
of $h$ to eliminate negations one at a time. In any circuit
of size less than $L_{\leq 0}(h)$, the function $g$ entering
the first NOT gate is monotone and its restriction
$g(\mathbf{1},\mathbf{0},Z)$ cannot coincide with $h(Z)$.
There are two possible directions of disagreement, and
the choice of majority is motivated by the need to
accommodate both. In particular, majority behaves as either
an AND gate or an OR gate depending on its third input:
$
\operatorname{Maj}_3(a,b,0)=a\wedge b,
\,\,
    \operatorname{Maj}_3(a,b,1)=a\vee b.
$
We cannot determine in advance the direction of
disagreement, so we place an independent copy of $T_j$ on
each branch. The fresh copy of $h$ guarantees a disagreement,
while majority ensures that one recursive branch survives
the restriction eliminating the first NOT gate.

More generally, the argument works with any monotone
three-input function $F$ satisfying
$
    F(1,b,0)=b,\,\, F(a,0,1)=a.
$
There are exactly three such functions:
$\operatorname{Maj}_3(a,b,c)$, $a\wedge(b\vee c)$,
and $b\vee(a\wedge c)$, of which the majority is the unique symmetric
one in the two recursive inputs.
Although higher-arity constructions are also possible, we did not consider them here.
\end{remark}

\begin{theorem}\label{thm:single-output}
For every \(\varepsilon>0\), there is an explicit family of
single-output monotone functions
\(f_n:\{0,1\}^{n}\to\{0,1\}\), computable in deterministic polynomial
time, such that every polynomial-size circuit family computing \(f_n\)
uses, for all sufficiently large \(n\), at least
\[
       \log n-(4+\varepsilon)\log\log n
\]
NOT gates. 
\end{theorem}

\begin{proof}
To obtain a superpolynomial monotone size lower bound while 
maximizing the recursion depth, we choose a constant 
$\delta\in(0,\varepsilon/2)$ and set
$
    k=\bigl\lceil(\log n)^{2+\delta}\bigr\rceil,
    \,\,\, m=k^2.
$
(The choice of $k$ ensures that $2^{\Omega(\sqrt{k})}$ is 
superpolynomial in $n$ while each copy of $h_k$ uses $m$ input 
variables. We then take the largest recursion depth $d$ for which 
the total number of input variables does not exceed $n$.) We use \(h=h_k\) in Equation \eqref{eq:recursion}, and let \(f_n\) be \(T_d\) on
its \(m(2^{d+1}-1)\leq n\) input bits; any remaining input bits are
ignored.

By Lemma~\ref{lem:amplification} and the monotone circuit lower bound from Equation~\eqref{eq:matching-seed}, any
circuit for \(f_n\) with at most \(d\) NOT gates has size at least
$
 2^{c\sqrt{k}}
 =2^{\Omega((\log n)^{1+\delta/2})}
 =n^{\omega(1)}.
$
Such a circuit therefore cannot have polynomial size. Finally,
\[
\begin{aligned}
d+1
 &=\left\lfloor\log(n/m+1)\right\rfloor\\
 &=\log n-(4+2\delta)\log\log n+O(1)\\
 &\geq\log n-(4+\varepsilon)\log\log n
\end{aligned}
\]
for all sufficiently large $n$, since $2\delta<\varepsilon$.
\end{proof}

\section{An NP-complete single-output construction}
\label{sec:np-complete}

We now use the preceding construction to study the negation
complexity of $\mathsf{NP}$-complete functions.
Here, we replace bipartite perfect matching with the Harnik--Raz
function, whose stronger monotone circuit lower bound allows us
to improve the parameters of our construction.  Harnik and Raz  established 
 a monotone size lower bound of 
$
    2^{\Omega((n/\log n)^{1/3})}
$
\cite{HarnikRaz2000}. This bound was subsequently
improved by Cavalar, Kumar, and Rossman~\cite{CavalarKumarRossman2022},
using robust sunflower lemmas, to
$2^{\Omega(\sqrt{n}/\log n)}$.

\begin{figure}[h]
    \centering
    \includegraphics[width=0.70\linewidth]{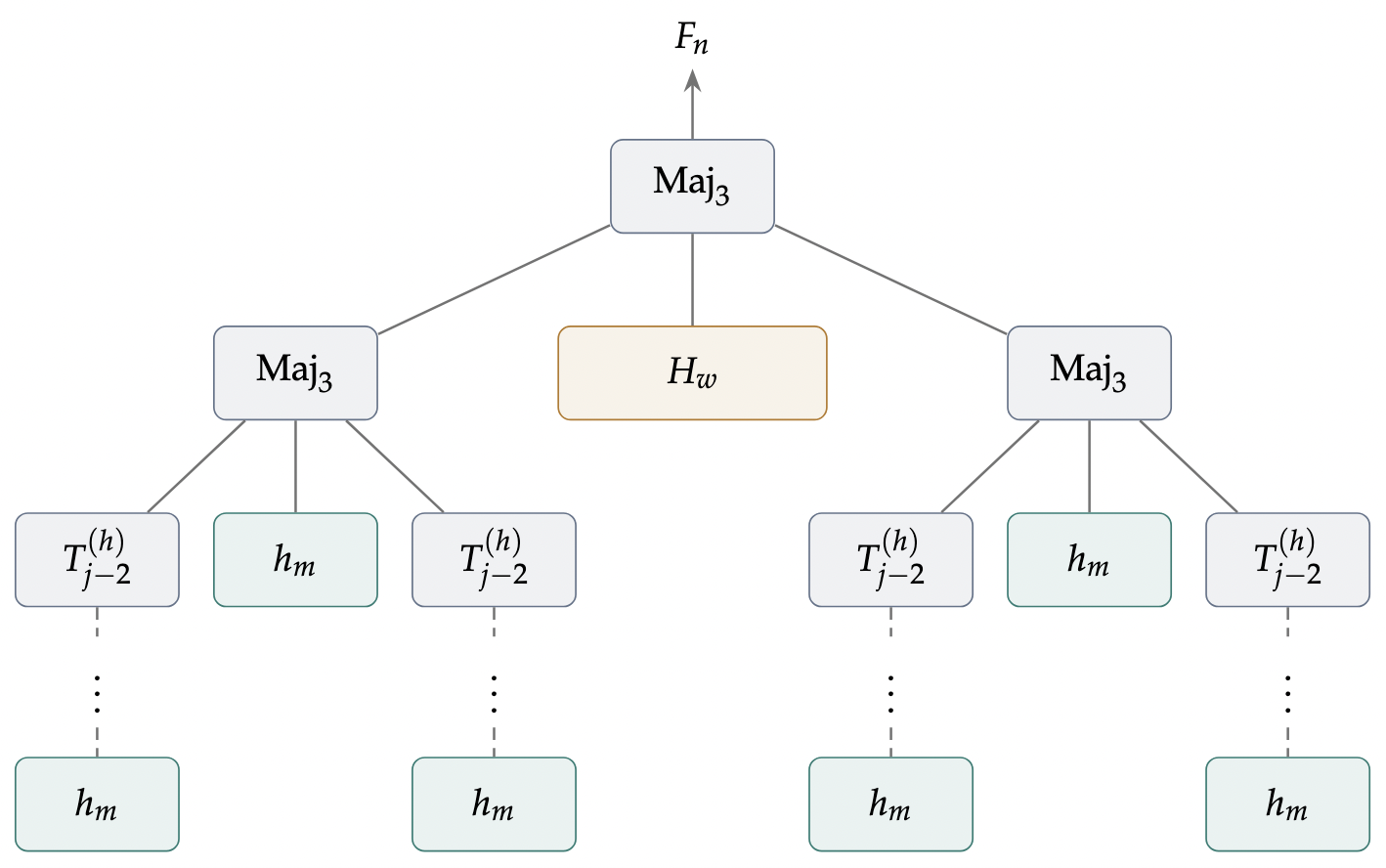}
    \caption{The recursive-majority construction with
    Harnik--Raz as the repeated test and HALF-CLIQUE
    as the test at the root.}
    \label{fig:np-complete-construction}
\end{figure}


Let $m$ be prime, and index the coordinates of
$x\in\{0,1\}^{m}$ by $\mathbb F_m$. For positive integers $c<k<m$,
put
$
  S_P=\{P(1),\ldots,P(k)\}\subseteq\mathbb F_m
$
for each polynomial $P\in\mathbb F_m[t]$ of degree less than $c$.
The Harnik--Raz function is
\[
 h_m(x)=1
 \,\,\Longleftrightarrow\,\,
 \exists P\in\mathbb F_m[t],\ \deg P<c:
 \ |S_P|\ge k/2
 \ \text{and}\ x_a=1\text{ for every }a\in S_P .
\]
We take $k=\Theta(\sqrt m)$ and
$c=\Theta(\sqrt m/\log m)$ with the constants specified in
\cite{CavalarKumarRossman2022}, which gives the monotone
circuit size lower bound
\begin{equation}\label{eq:hr-seed-bound}
    L_{\leq 0}(h_m)\geq
    2^{\Omega(\sqrt m/\log m)}.
\end{equation}
Let $T^{(h)}_i$ denote the recursive construction
as in Equation \eqref{eq:recursion} with $h_m$, on $m(2^{i+1}-1)$
input bits. By Lemma~\ref{lem:amplification},
\begin{equation}\label{eq:hr-amplification}
    L_{\leq i}(T^{(h)}_i)\geq L_{\leq 0}(h_m).
\end{equation}

To ensure $\mathsf{NP}$-completeness without sacrificing
the negation lower bound, we leverage a useful feature of
the recursive-majority construction: the function at the
root need not be the same as the function used throughout
the recursion.

\begin{lemma}\label{lem:generalized-amplification}
Let $h$ and $H$ be nonconstant monotone functions,
and let $T_i$ be defined as in Equation~\eqref{eq:recursion}
with seed $h$. For $j\geq 1$, define
$
    U_j(X,Y,Z)=
    \operatorname{Maj}_3(T_{j-1}(X),T_{j-1}(Y),H(Z)).
$
Then
$
    L_{\leq j}(U_j)
    \geq \min\{L_{\leq 0}(h),L_{\leq 0}(H)\}.
$
\end{lemma}

\begin{proof}
The proof follows that of
Lemma~\ref{lem:amplification}, with $H$ in place of
$h$ at the root and
$S=\min\{L_{\leq 0}(h),L_{\leq 0}(H)\}$.
\end{proof}

Since $U_j(\mathbf{1},\mathbf{0},Z)=H(Z)$,
we ensure $\mathsf{NP}$-hardness by choosing an
appropriate function $H$. At the root we take $H=H_w$, the HALF-CLIQUE function.
For $s=\lfloor w/2\rfloor$ and $t=\lfloor\log s\rfloor$,
$\mathrm{CLIQUE}_{s,t}$ is a restriction of $H_w$. Consequently via \cite{RazborovClique1985},
\begin{equation}\label{eq:half-clique-bound}
    L_{\leq 0}(H_w)
    \geq s^{\Omega(t)}
    =2^{\Omega((\log w)^2)}.
\end{equation}

We now have all the ingredients for our
$\mathsf{NP}$-complete construction.

\begin{theorem}\label{thm:np-complete-variant}
For every fixed $\varepsilon>0$, there is an explicit family
$F_n:\{0,1\}^n\to\{0,1\}$ of monotone, single-output Boolean
functions such that the language
$\{x:F_{|x|}(x)=1\}$ is $\mathsf{NP}$-complete and every polynomial-size circuit
family computing $F_n$ uses at least
\[
    \log n-2\log\log n
    -(2+\varepsilon)\log\log\log n
\]
NOT gates for all sufficiently large $n$.
\end{theorem}

\begin{proof}
For sufficiently large $n$, write $L=\log n$ and let $m$ be
the least prime at least $L^2(\log L)^{2+\varepsilon}$.
Set $w=\lfloor\sqrt{n/8}\rfloor$ and
\[
    Q=\binom w2,
    \,\,\,
    j=\left\lfloor\log\frac{Q}{m}\right\rfloor.
\]
Since $Q=\Theta(n)$ and $m=\operatorname{polylog}(n)$,
we have $j\geq 1$. Define
\begin{equation}\label{eq:np-complete-function}
 F_n(X,Y,Z)=
 \operatorname{Maj}_3\bigl(
       T^{(h)}_{j-1}(X),
       T^{(h)}_{j-1}(Y),
       H_w(Z)
     \bigr),
\end{equation}
that is, $F_n=U_j$ with $h=h_m$ and $H=H_w$,
ignoring any remaining input bits. The blocks use $
       2m(2^j-1)+Q\le 3Q<n
$
bits, so this defines an $n$-input function, which is monotone and
has one output bit.
By Equation \eqref{eq:hr-seed-bound},
\[
 L_{\le0}(h_m)
    \ge 2^{\Omega(\sqrt m/\log m)}
    =2^{\Omega(L(\log L)^{\varepsilon/2})}
    =n^{\omega(1)}.
\]
Equation \eqref{eq:half-clique-bound} likewise gives
$L_{\le0}(H_w)=n^{\omega(1)}$. Lemma
\ref{lem:amplification} therefore shows that a circuit with
at most $j$ NOT gates for $F_n$ has superpolynomial size. Since
$m=\Theta_n(L^2(\log L)^{2+\varepsilon})$ and $Q=\Theta(n)$,
\[
 j=\log n-2\log\log n
       -(2+\varepsilon)\log\log\log n
\]
as claimed.
\end{proof}

\section{A logarithmic negation lower bound for CLIQUE}
\label{sec:clique}

The preceding construction establishes a negation lower bound
for an NP-complete function by embedding CLIQUE into
the recursive-majority construction. We can reverse the direction here and embed the recursive-majority construction
into CLIQUE itself.

Below $h_\ell$ is the bipartite perfect matching function on an
$\ell\times\ell$ adjacency matrix, and let $T_j^{(h_\ell)}$ denote
the recursive-majority construction from Equation \eqref{eq:recursion} with $h_\ell$. By Lemma~\ref{lem:amplification} and Equation
\eqref{eq:matching-seed},
\begin{equation}\label{eq:matching-clique-amplification}
    L_{\leq j}(T_j^{(h_\ell)})
    \geq L_{\leq 0}(h_\ell)
    \geq 2^{\Omega(\sqrt{\ell})}.
\end{equation}

We show that $T_j^{(h_\ell)}$ is a monotone projection of a CLIQUE
function on a graph with $O(2^j\ell^2)$ vertices. This bound is
linear in the number of input bits of $T_j^{(h_\ell)}$, which is
$(2^{j+1}-1)\ell^2$.

\begin{lemma}\label{lem:matching-clique-projection}
For every $j,\ell\geq 1$, there exist integers $M,q$ with
$M\leq O(2^j\ell^2)$ and a monotone projection $\pi$ such that
$
    T_j^{(h_\ell)}=\mathrm{CLIQUE}_{M,q}\circ\pi.
$
In particular, for every $r\geq 0$,
$
    L_{\leq r}(\mathrm{CLIQUE}_{M,q})
    \geq L_{\leq r}(T_j^{(h_\ell)}).
$
\end{lemma}

\begin{proof}
Following the idea of the classical reduction from
SAT to CLIQUE \cite{Karp1972}, we encode accepting
certificates of $T_j$ as cliques in a multipartite
graph, which we here call the compatibility graph. We ensure that the reduction is a monotone
projection by assigning each edge either a constant
or an original input variable.

We view $T_j$ as a tree of majority gates with copies of
$h_{\ell}$ at its leaves. An accepting
certificate selects two accepting children at each active
majority gate and specifies a perfect matching at each
active leaf, with the root necessarily active. Building on this, we construct a multipartite graph with the following parts:
\begin{itemize}
    \item For each majority gate $u$, a part $A_u$ with
    vertices labeled $\bot,\{1,2\},\{1,3\},\{2,3\}$, where $\bot$
    denotes inactivity and each pair specifies the two
    selected children. Discard $\bot$ at the root.

    \item For each leaf $v$ and row $a\in[\ell]$,
    a part $B_{v,a}$ with vertices labeled by $\bot,1,\ldots,\ell$,
    indicating either inactivity or the column matched
    to row $a$.
\end{itemize}

There are no edges within a part. Between distinct parts, we
assign edge labels according to the following
constraints:
\begin{enumerate}
    \item If a majority gate $u'$ is the $i$-th child of $u$,
    the vertex labeled $\bot$ in $A_{u'}$ is adjacent to exactly
    those vertices in $A_u$ labeled by $\bot$ or by a pair
    $\{j,k\}$ with $i\notin\{j,k\}$. Every other vertex in
    $A_{u'}$ is adjacent to exactly those vertices in $A_u$
    labeled by a pair containing $i$.

    \item If a leaf $v$ is the $i$-th child of
    $u$, the edge between a vertex $\sigma$ in $A_u$ and
    a vertex $b$ in $B_{v,a}$ receives label
    \[
    \begin{cases}
        x^{(v)}_{a,b},
            & i\in\sigma,\ b\in[\ell],\\
        1,  & i\notin\sigma,\ b=\bot,\\
        0,  & \text{otherwise},
    \end{cases}
    \]
    where $\bot$ selects no children.

    \item For distinct rows $a,a'$ of the same matching
    leaf $v$, two vertices in $B_{v,a}$ and $B_{v,a'}$
    are adjacent iff both are inactive or
    both specify distinct columns.
\end{enumerate}
All other edges between distinct parts receive label $1$.

Let $q$ be the number of parts. Since each part is an
independent set, a clique of size $q$ selects exactly
one vertex from each part. By construction, such cliques
correspond precisely to accepting certificates of $T_j$.

The recursion contains $2^j-1$ majority gates and
$2^{j+1}-1$ matching leaves. Hence
$
    q=(2^j-1)+\ell(2^{j+1}-1)
$
and
$
    M\leq 4(2^j-1)
       +\ell(\ell+1)(2^{j+1}-1)
       =O(2^j\ell^2).
$
Since each edge label here is either a constant or an input
variable, we obtain a monotone projection
$\pi$ satisfying
$
    T_j=\mathrm{CLIQUE}_{M,q}\circ\pi.
$
\end{proof}

To obtain a lower bound at a natural clique threshold
rather than one determined by the parameters of the construction, we transfer the lower bound to
HALF-CLIQUE.
By the standard padding argument: $\mathrm{CLIQUE}_{M,q}$
is a monotone projection of $H_w$ whenever
$1\leq q\leq M\leq\lfloor w/2\rfloor$.
Consequently, for every $r\geq 0$,
\[
    L_{\leq r}(H_w)
    \geq L_{\leq r}(\mathrm{CLIQUE}_{M,q})
    \geq L_{\leq r}(T_j).
\]

\begin{theorem}
\label{thm:clique-log-negations}
For every fixed $\varepsilon>0$, every polynomial-size
circuit family computing HALF-CLIQUE on $w$ vertices
requires at least
\[
 \log w-(4+\varepsilon)\log\log w
       -O(1)
\]
NOT gates for all sufficiently large $w$.

Writing $n=\binom{w}{2}$ for the number
of input bits, the number of NOT gates required is
at least
$ \frac12\log n
 -(4+\varepsilon)\log\log n  -O(1)
$.
\end{theorem}

\begin{proof}
Fix $\varepsilon>0$ and put
$
 \ell=\left\lceil
       (\log w)^{2+\varepsilon/2}
      \right\rceil.
$
Let $K$ be an absolute constant such that the graph
in Lemma~\ref{lem:matching-clique-projection}
has at most $K2^j\ell^2$ vertices, and choose
\[
 j=\left\lfloor
       \log\frac{w}{2K\ell^2}
    \right\rfloor.
\]
For sufficiently large $w$, we have $j\ge1$. By this choice of parameters, the associated graph
has at most $\lfloor w/2\rfloor$ vertices.
\[
 \begin{aligned}
 L_{\le j}(H_w)
 &\ge L_{\le j}(T_j^{(h_\ell)}) \ge L_{\le0}(h_{\ell})\\
 &\ge 2^{\Omega(\sqrt{\ell})}\\
 &=2^{\Omega((\log w)^{1+\varepsilon/4})}\\
 &=w^{\omega(1)}.
 \end{aligned}
\]
As a result, every polynomial-size circuit family
computing $H_w$ must use more than $j$ NOT
gates for all sufficiently large $w$. Since
\[
 j=\log w-2\log\ell-O(1)
   =\log w-(4+\varepsilon)\log\log w-O(1),
\]
we establish the claimed negation lower bound.
\end{proof}

Amano and Maruoka \cite{AmanoMaruoka2005} established a
superpolynomial size lower bound for $\mathrm{CLIQUE}_{w,k}$
with $k=\lfloor(\log w)^{3\sqrt{\log w}}\rfloor$ and at most
$\lfloor\tfrac16\log\log w\rfloor$ NOT gates, and asked whether
the negation bound could be increased to $\omega(\log\log w)$
\cite[Section~6]{AmanoMaruoka2005}.
The following corollary answers their question affirmatively
at their original clique threshold.

\begin{corollary}\label{cor:amano-maruoka}
Let $k=\lfloor(\log w)^{3\sqrt{\log w}}\rfloor$ and
$j=\lfloor\tfrac14\log k\rfloor$.
Then
$
    L_{\leq j}(\mathrm{CLIQUE}_{w,k})
    \geq 2^{\Omega(k^{3/8})}
    = w^{\omega(1)},
$
where
$
    j=\tfrac34\sqrt{\log w}\log\log w+O(1).
$
\end{corollary}

\begin{proof}
Set
$\ell=\lfloor k^{3/4}/4\rfloor$.
Lemma~\ref{lem:matching-clique-projection} gives a compatibility
graph with $q\leq k$ parts and $M=O(k^{7/4})=w^{o(1)}$ vertices.
Joining it to a $(k-q)$-clique and padding with isolated
vertices proves the claim,
$
    L_{\leq j}(\mathrm{CLIQUE}_{w,k})
    \geq L_{\leq j}(T_j)
    \geq 2^{\Omega(k^{3/8})}
    = w^{\omega(1)}.
$
\end{proof}

\section{An upper bound on negations for monotone functions}
\label{sec:monotone-negation-upper}

The proof of Fischer's Theorem \cite{Fischer1975} uses a
polynomial-size inverter that computes the negations of all $n$
input bits with at most $\lceil\log_2(n+1)\rceil$ NOT gates.
For a monotone function $f$ with a small circuit, we improve this
bound by giving the inverter fewer inputs. We partition the
Hamming-weight layers into consecutive blocks of constant width
and use Dunne's pseudo-complement criterion
\cite{Dunne1988,Jukna2023PseudoComplements} to build a small monotone
circuit that agrees with $f$ on each block. To combine these circuits,
we use the inverter to negate only the thresholds at the internal
block boundaries.

\begin{lemma}
\label{lem:consecutive-layer-simulation}
Let $f:\{0,1\}^n\to\{0,1\}$ be monotone and have a circuit of
size $s$. For $0\le a\le b\le n$, put $d=b-a+1$. The function
\[
    F_{a,b}(x)=
    \begin{cases}
        0, & |x|<a,\\
        f(x), & a\le |x|\le b,\\
        1, & |x|>b
    \end{cases}
\]
has a monotone circuit of size $n^{d+O(1)}(s+1)$.
\end{lemma}

\begin{proof}
We induct on $d$. Write $F=F_{a,b}$.
By Dunne's pseudo-complement criterion
\cite{Dunne1988,Jukna2023PseudoComplements}, we may replace the
negated input literals $\neg x_i$ in a De Morgan circuit for $F$
by monotone functions $h_i$ satisfying
$F|_{x_i=0}\le h_i\le F|_{x_i=1}$, as follows.

Let $y=x_{-i}$ denote $x$ with its $i$th coordinate removed, and set
\[
    h_i(y)=\bigl(F|_{x_i=0}\bigr)(y)
           \lor\operatorname{Thr}_b(y).
\]
The lower inequality holds by construction. For the upper inequality,
monotonicity gives $F|_{x_i=0}\le F|_{x_i=1}$, and
$\bigl(F|_{x_i=1}\bigr)(y)=1$ whenever $|y|\ge b$.
If $a=b$, then $h_i=\operatorname{Thr}_a$. Otherwise $h_i$
is the function in the lemma for $f|_{x_i=0}$ on the shorter
interval $[a,b-1]$, hence the induction hypothesis provides a
monotone circuit for it.

Before substitution, we compute $F$ as
\[
    F=\operatorname{Thr}_{b+1}\lor
      \bigl(\operatorname{Thr}_a\land f\bigr).
\]
Each recursive call here shortens the interval by one layer
and fixes an additional input of $f$ to zero.
Because restriction does not increase circuit size,
the circuit before substitution has size $O(s+n^2)$
at every step. Each $h_i$ is computed once and its output
is shared among all occurrences of $\neg x_i$.
When $a=b$, the functions $h_i$ are thresholds with
monotone circuits of size $O(n^2)$.
Hence the recursion tree has branching factor at most $n$
and depth at most $d$, with the threshold circuits as leaves.
It contains at most $1+n+\cdots+n^d$ nodes, each contributing
$O(s+n^2)$ gates, giving a total size of $
n^{d+O(1)}(s+1).
$
\end{proof}

\begin{theorem}
\label{thm:monotone-negation-upper}
For every fixed integer $c\ge1$, every monotone family in
$\mathsf{P}/\mathrm{poly}$ has polynomial-size circuits with at most
$\lceil\log_2 n\rceil-c$ NOT gates for all sufficiently large $n$.
\end{theorem}

\begin{proof}
Let $f$ be the $n$-input member of the family, with a circuit of
size $s$. We may assume $f(0^n)=0$, otherwise monotonicity
forces $f\equiv 1$.

Set $D=2^c$ and $r=\lceil\log_2 n\rceil-c$, and assume $n>D$.
Partition the positive Hamming weights into $K=\lceil n/D\rceil$
consecutive blocks of at most $D$ layers. Write the $j$th block
as $[a_j,a_{j+1})$, with $a_1=1$ and $a_{K+1}=n+1$.
Let $H_j$ be the monotone circuit for $F_{a_j,a_{j+1}-1}$
given by Lemma~\ref{lem:consecutive-layer-simulation}. Then
\[
    f(x)=
    \bigvee_{j=1}^{K}
    \left(H_j(x)\land
          \neg\operatorname{Thr}_{a_{j+1}}(x)\right).
\]
The $j$th term agrees with $f$ on the $j$th block and is zero outside it.

Since $\operatorname{Thr}_{a_{K+1}}\equiv 0$, merely the $K-1$
internal thresholds need to be complemented. Fischer's inverter
\cite{Fischer1975} computes the complements of $m$ input bits
jointly in polynomial size using at most
$\lceil\log_2(m+1)\rceil$ NOT gates. We apply it with $m=K-1$.
Since $n\le D2^r$, we have $K\le 2^r$, so the inverter uses
at most $r$ NOT gates.

The $K\le n$ block circuits have total size
$n^{d+O(1)}(s+1)$, and the thresholds, inverter, and final
AND and OR gates add only polynomial size. As $D$ is fixed
and $s$ is polynomial in $n$, the resulting circuit is polynomial size.
\end{proof}
\section{Circuit complexity near Fischer's negation bound}
\label{sec:fischer-threshold}
Finally, we present our results on how close one can get
to Fischer's bound while still establishing finite
superpolynomial circuit size lower bounds. 

Tanaka and Nishino provided an explicit
single-output Boolean function for which removing a single NOT gate
increases the optimal circuit size by a factor of
$2^{\Omega(n^{1/6-o(1)})}$~\cite{TanakaNishino1996} as follows.
For $n=2^m-1$ with $m\geq 3$, put $q=(n-1)/2$ and let $g$ be Tardos's
polynomial-time monotone function on $q+2$ bits~\cite{Tardos1987}.
\cite{TanakaNishino1996}'s approach was to take the parity of the value of $g$ and $q-1$ auxiliary bits,
$
    H_n(w,x)=w_1\oplus\cdots\oplus w_{q-1}\oplus g(x).
$ This construction established a gap
between polynomial-size circuit size at Fischer's bound $\mathrm{Fisch}(n)$
and exponential circuit size at $\mathrm{Fisch}(n)-2$
negations, without determining at
which of the two intermediate transitions the exponential
increase occurs. \cite{SungTanaka2002} subsequently pinpointed
the size jump from $\mathrm{Fisch}(n)$ to $\mathrm{Fisch}(n)-1$, crucially for the
two-output map $(H_n,\neg H_n)$ rather than a single-output
function.

Our construction similarly uses parity to exhaust the
available negations. However, directly replacing Tardos's
function in the construction of \cite{TanakaNishino1996} by an
$\mathsf{NP}$-complete predicate would make the resulting
language $\mathsf{coNP}$-hard as well, since fixing the
auxiliary bits to have odd parity gives the complement of
the predicate. (Establishing membership in $\mathsf{NP}$
would therefore require proving $\mathsf{NP}=\mathsf{coNP}$.)

We instead confine parity to the lower Hamming-weight
layers of the Boolean cube and use a monotone clique
on the upper layers. Using this, we establish the stronger lower bound on the circuit size as $2^{\widetilde{\Omega}(n^{1/4})}$ 
at $\mathrm{Fisch}(n)-2$ NOT gates for an explicit
single-output family defining an $\mathsf{NP}$-complete
language.

\begin{theorem}\label{thm:two-below-fischer}
There exists an explicit single-output Boolean function
family $(F_n)_{n\geq 1}$ defining an NP-complete language
such that, for every sufficiently large $n=2^m-1$,
$$
  L_{\leq \mathrm{Fisch}(n)-2}(F_n) \geq 2^{\widetilde{\Omega}(n^{1/4})}
$$
\end{theorem}

Recall that an increasing chain is a sequence
$
    x^{(0)}<x^{(1)}<\cdots<x^{(\ell)}.
$
A decrease of a Boolean function $f$ along such a chain
is an index $i$ for which
$
    f(x^{(i)})=1,\,\,
    f(x^{(i+1)})=0.
$
Let $d(f)$ denote the maximum number of decreases of $f$
along an increasing chain. Markov's Theorem \cite{Markov1958}
states that the minimum number of NOT gates in any
circuit computing $f$ is
\[
    I(f)=\lceil\log_2(d(f)+1)\rceil.
\]

Let $C$ be a Boolean circuit with $r$ NOT gates and 
$z_C(x)=(z_1(x),\ldots,z_r(x))$ denote their outputs in
topological order. Then for any $x\leq y$, we have
$
    z_C(x)\geq_{\mathrm{lex}}z_C(y),
$
with strict inequality whenever $C(x)>C(y)$. Thus, along any increasing chain, the vector of NOT gate
outputs can undergo at most $2^r-1$ strict lexicographic
decreases, and every decrease of the function computed by
$C$ requires at least one such decrease.

\begin{lemma}
\label{lem:negation-exhaustion}
Let $h:\{0,1\}^n\to\{0,1\}$ be monotone, and let
$r\geq 1$ satisfy
$
    a:=2^{r+1}-3<n.
$
Define
\[
    F_{h,r}(x)=
    \begin{cases}
        \mathbf{1}[|x|\text{ is even}],
            & |x|\leq a,\\
        h(x), & |x|>a.
    \end{cases}
\]
Then the following hold.
\begin{enumerate}
    \item $I(F_{h,r})=r$.
    \item In every circuit computing $F_{h,r}$ with at
          most $r$ NOT gates, every NOT output is
          identically zero on the region $|x|\geq a$.
    \item For every subcube $Q$ contained in the region
          $|x|>a$,
          $
              L_{\leq r}(F_{h,r})
              \geq L_{\leq0}(h|_Q).
          $
\end{enumerate}
\end{lemma}

\begin{proof}
Along any maximal chain, the output alternates between
$1$ and $0$ up to weight $a$, undergoing exactly
$
    \frac{a+1}{2}=2^r-1
$
decreases. Since the value at weight $a$ is zero and the
function is monotone above weight $a$, no further decrease
can happen. Every increasing chain can be refined and extended
to a maximal chain without reducing its number of decreases.
Thus, $d(F_{h,r})=2^r-1$, and Markov's Theorem gives
\[
    I(F_{h,r})=\lceil\log_2(2^r)\rceil=r.
\]

Let $C$ be a circuit computing $F_{h,r}$ with at most
$r$ NOT gates and hence exactly $r$ NOT gates.
Fix an arbitrary input $x$ of weight at least $a$ and
consider a maximal chain passing through $x$.
By weight $a$, the function has undergone $2^r-1$
decreases, forcing at least $2^r-1$ strict lexicographic
decreases of $z_C$. Since there are only $2^r$ possible
states, $z_C$ must equal $0^r$ at weight $a$.
As $z_C$ is lexicographically nonincreasing along the
chain, we have $z_C(x)=0^r$.
Thus, every NOT output is identically zero throughout
the region $|x|\geq a$.

Finally restricting $C$ to a subcube $Q$ contained in
$|x|>a$ and replacing every NOT output by zero provides
a monotone circuit computing $h|_Q$ without increasing
the circuit size. Hence
$
    L_{\leq r}(F_{h,r})
    \geq L_{\leq 0}(h|_Q).
$
\end{proof}

\begin{proof}[Proof of Theorem~\ref{thm:two-below-fischer}]
We now apply Lemma~\ref{lem:negation-exhaustion} to
a clique predicate.
Let
$
    n=2^m-1,\,\, r=m-2,
$
and set
$
    a=2^{r+1}-3=\frac{n-5}{2}.
$
Let $w$ be the largest integer satisfying
$
    \binom{w}{2}\leq n,
$
and put
$
    v=\lfloor w/2\rfloor.
$
Thus $w=\Theta(\sqrt{n})$ and
$v=\Theta(\sqrt{n})$. Interpret the first $\binom{w}{2}$ input variables as
the edge indicators of an undirected graph $G_x$ on
$w$ vertices. The remaining variables contribute to
the Hamming weight but not to the graph predicate.

Define
\[
    F_n(x)=
    \begin{cases}
        \mathbf{1}[|x|\text{ is even}],
            & |x|\leq a,\\[2mm]
        \mathbf{1}\!\left[
            \omega(G_x)\geq
            w-v+\lceil v/2\rceil
        \right],
            & |x|>a,
    \end{cases}
\]
where $\omega(G)$ denotes the clique number of $G$.
At lengths not of the form $2^m-1$ with $m\geq 3$,
define $F_n$ to be identically zero.

Since adding edges cannot decrease the clique number,
the clique predicate defining $F_n$ on the region $|x|>a$
is monotone. Lemma~\ref{lem:negation-exhaustion} gives
$I(F_n)=r=\mathrm{Fisch}(n)-2$.

Choose a set $V$ of $v$ graph vertices and fix all input
variables to one except those corresponding to edges
internal to $V$.
Every input in the resulting subcube $Q$ has weight
at least
\[
    n-\binom{v}{2}
    \geq \frac{3n}{4}
    >a,
\]
where we have used
$\binom{v}{2}\leq \frac14\binom{w}{2}\leq n/4$.
Since the vertices outside $V$ form a clique and are
adjacent to every vertex in $V$, for every $x\in Q$,
\[
    \omega(G_x)=w-v+\omega(G_x[V]).
\]
It follows that $F_n|_Q=H_v$.

Put $u=\lfloor v/2\rfloor=\Theta(\sqrt n)$.
By the padding argument preceding
Theorem~\ref{thm:clique-log-negations},
$\mathrm{CLIQUE}_{u,k}$ is a monotone projection of $H_v$
for every $2\leq k\leq u$.
By Corollary~5 of B{\l}asiok and Meierh\"ofer
\cite{BlasiokMeierhofer2025}, for every sufficiently large $u$
there is a clique size $2\leq k\leq u$ such that every monotone
circuit computing $\mathrm{CLIQUE}_{u,k}$ on $u$-vertex graphs
has size at least $2^{\widetilde{\Omega}(\sqrt{u})}$.
Fix such a $k$. By the projection above and
Lemma~\ref{lem:negation-exhaustion}, we obtain 
\[
\begin{aligned}
    L_{\leq \mathrm{Fisch}(n)-2}(F_n)
    &\ge L_{\leq 0}(H_v)\\
    &\ge L_{\leq 0}(\mathrm{CLIQUE}_{u,k})\\
    &\ge 2^{\widetilde{\Omega}(\sqrt u)}
     = 2^{\widetilde{\Omega}(n^{1/4})}.
\end{aligned}
\]

Clearly $\mathcal{L}_F=\{x:F_{|x|}(x)=1\}$ belongs
to $\mathsf{NP}$. For $\mathsf{NP}$-hardness, given a CLIQUE
instance $(G,k)$ on $s$ vertices with $2\leq k\leq s$,
choose the least admissible length $n=2^m-1$ for which
$v\geq 2s$.
Since $v=\Theta(\sqrt n)$, we have $n=O(s^2)$.
The same padding argument shows that $\mathrm{CLIQUE}_{s,k}$
is a monotone projection of $H_v$, which is itself a
restriction of $F_n$.
\end{proof}

We finally show that improving the bound from the preceding section even by a single
gate (while keeping the superpolynomial size) would imply $\mathsf{NP}\nsubseteq\mathsf{P/poly}$.

\begin{theorem}\label{thm:one-below-barrier}
Suppose that $\mathsf{NP}\subseteq\mathsf{P/poly}$.
Then, for every single-output Boolean function family
$(f_n)_{n\geq 1}$ defining a language in $\mathsf{NP}$,
there exists a constant $c$ such that
$
    L_{\leq \mathrm{Fisch}(n)-1}(f_n)= O(n^c)
$
at every input length $n$ for which
$I(f_n)\leq \mathrm{Fisch}(n)-1$.
\end{theorem}

Note that the assumption $I(f_n)\leq \mathrm{Fisch}(n)-1$
holds automatically for every single-output Boolean function
when $n+1$ is not a power of two.
When $n=2^m-1$, the only excluded functions are those
that alternate between $1$ and $0$ along some maximal
increasing chain, starting at $1$.

We will partially follow the strategy used in the proof of
Theorem~\ref{thm:monotone-negation-upper}, which involves partitioning
the Boolean cube into regions spanning a constant
number of consecutive Hamming-weight layers and using
negations to select the appropriate region. Previously, since the function itself was monotone, a
partition based merely on Hamming weight was sufficient.
For a nonmonotone function, we must also
make sure that the function behaves monotonically
within each region.

To this end, we introduce 
$R(x)$ (the rank of $x$), defined precisely below and whose
level sets define the regions of the partition.
We construct $R$ by taking into account both the
Hamming weight of $x$ and the decreases of $f$
along increasing chains ending at $x$.

\begin{proof}[Proof of Theorem~\ref{thm:one-below-barrier}]
Assume $\mathsf{NP}\subseteq\mathsf{P/poly}$, fix
$f=f_n$ with $I(f)\leq \mathrm{Fisch}(n)-1$, and put $M=2^{\mathrm{Fisch}(n)-1}$.
By Markov's Theorem, $d(f)\leq M-1$.

For each $x$, let $d_x$ denote the maximum number of
decreases of $f$ along an increasing chain from $0^n$
to $x$. By extending chains, we see that $d_x$ is
nondecreasing and that $d_y\geq d_x+1$ whenever
$x\leq y$ with $f(x)=1$ and $f(y)=0$.

The level sets of $d_x$ therefore partition the Boolean
cube into at most $M$ regions on each of which $f$ is
monotone. However, these regions may span arbitrarily
many Hamming-weight layers. To control their width,
i.e., to obtain regions that each lie within a constant number of
consecutive layers, consider
\[
    j(x)=\left\lfloor\frac{|x|+1-f(x)}{2}\right\rfloor.
\]
For $x<y$, the numerator is nondecreasing and increases
by at least two whenever $f(x)=1$ and $f(y)=0$.
Hence $j$ is nondecreasing and strictly increases
across every decrease of $f$. Since $j(0^n)=0$,
we have $d_x\leq j(x)$.

Although the level sets of $j$ are contained in at most
three consecutive Hamming-weight layers, we have
$j(x)\leq M$ since $n+1\leq 2M$, potentially giving
one region too many. We therefore define the rank
of $x$ by
\[
    R(x)=\max\{j(x)-1,d_x\}.
\]
By the preceding inequalities,
\[
    j(x)-1\leq R(x)\leq j(x),
    \,\,\, 0\leq R(x)\leq M-1.
\]
Since both terms defining $R$ are nondecreasing and
strictly increase across every decrease of $f$, the
level sets of $R$ partition the Boolean cube into at
most $M$ regions on each of which $f$ is monotone.
Moreover, $R(x)=t$ implies $j(x)\in\{t,t+1\}$,
and hence
$
    2t-1\leq |x|\leq 2t+3.
$
Thus, each region spans at most five consecutive
Hamming-weight layers.

As in the proof of
Theorem~\ref{thm:monotone-negation-upper},
we introduce threshold predicates
\[
\begin{aligned}
    T_t(x)
    &=\mathbf{1}[R(x)\geq t]\\
    &=\mathbf{1}[j(x)\geq t+1]
      \lor\mathbf{1}[d_x\geq t],
      \quad 1\leq t\leq M-1,
\end{aligned}
\]
with $T_0\equiv 1$ and $T_M\equiv 0$. Define
\[
    G_t(x)=T_{t+1}(x)\lor(T_t(x)\land f(x)),
    \quad 0\leq t\leq M-1.
\]
The function $G_t$ agrees with $f$ on the region
$R(x)=t$, is zero on earlier regions, and is one
on later regions. Both $T_t$ and $G_t$
are monotone. The bounds relating $R(x)$ to Hamming
weight imply that their nonconstant behavior is
confined to at most five consecutive layers.

We now establish that these predicates have
polynomial-size ordinary circuits. By our assumption,
let $C_n$ be a polynomial-size circuit computing $f_n$.
Given a circuit $C$, an input $x$, and an integer $t$,
deciding whether there exists an increasing chain
from $0^n$ to $x$ containing at least $t$ decreases
of the function computed by $C$ is in $\mathsf{NP}$:
the chain contains at most $n+1$ inputs, and its
decreases can be verified by evaluating $C$.
By $\mathsf{NP}\subseteq\mathsf{P/poly}$, hardwiring
$C=C_n$ therefore gives polynomial-size circuits
for $[d_x\geq t]$, with size bounds uniform over $t$.

Since $j(x)$ is determined by $|x|$ and $f(x)$,
the definitions of $T_t$ and $G_t$ give polynomial-size
ordinary circuits for both.
Through Lemma~\ref{lem:consecutive-layer-simulation}
we obtain polynomial-size monotone circuits for them,
whose total size is polynomial since $M=O(n)$.

Finally, we reconstruct $f$ by
\[
    f(x)=
    \bigvee_{t=0}^{M-1}
    \left(G_t(x)\land\neg T_{t+1}(x)\right).
\]
Every term except the one indexed by $t=R(x)$
vanishes and that term equals $f(x)$.
Negations are therefore needed only to complement
the $M-1$ internal threshold predicates, which,
by Fischer's inverter, can be
done simultaneously with polynomial size overhead
using at most
$
    \lceil\log_2 M\rceil=\mathrm{Fisch}(n)-1
$
NOT gates.
\end{proof}

\begin{corollary}\label{cor:one-below-equivalence}
$\mathsf{NP}\nsubseteq\mathsf{P/poly}$ if and only if
there is a single-output family $(f_n)_{n\geq 1}$
in $\mathsf{NP}$ for which
$L_{\leq\mathrm{Fisch}(n)-1}(f_n)$ is finite
at every input length but is not polynomially bounded.
\end{corollary}

\begin{proof}
If such a family exists, then $\mathsf{NP}\nsubseteq\mathsf{P/poly}$
by Theorem~\ref{thm:one-below-barrier}, since finiteness gives
$I(f_n)\leq\mathrm{Fisch}(n)-1$ at every length.
Conversely, suppose $\mathsf{NP}\nsubseteq\mathsf{P/poly}$ and take
the monotone family $(f_n)$ from Theorem~\ref{thm:np-complete-variant}.
Each $f_n$ has a monotone DNF and hence can be computed with zero
NOT gates. A polynomial-size circuit family for $(f_n)$, even with
unrestricted negations, would imply $\mathsf{NP}\subseteq\mathsf{P/poly}$
by $\mathsf{NP}$-completeness.
\end{proof}

\section{Acknowledgments}
I am grateful to Stasys Jukna, Bruno Cavalar, and Joshua Grochow for their swift and valuable feedback on the manuscript, and especially to Joshua Grochow for his thoughtful suggestions on the writing. I also wish to acknowledge the authors of the works cited here, whose ideas and results over the years have informed this paper. This work was supported by the Templeton World Charity Foundation under Grant No. 20650, Building Diverse Intelligences through Compositionality and Mechanism Design, and additionally by the J. Grochow and R. Frongillo start-up
funds at the University of Colorado Boulder. \\

\textbf{AI Statement.}
The author describes below the role of AI tools in
the research process and distinguishes their contributions
from her own.

While working on explicit graph constructions for another project, the author was stress-testing several approaches in conversation with an AI model (ChatGPT Astra 6.2). One of these involved a recursive-majority construction built from perfect matchings which the author had devised. ChatGPT noted a connection between her construction and a seemingly unrelated problem in circuit complexity, which turned out to be the open question originally posed by Jukna as stated in this paper, and the author recognized that her construction could in fact resolve it. 
Although the connection underlying Theorem~\ref{thm:single-output} was suggested by ChatGPT, the author independently completed its proof. She pursued further questions on negation lower bounds on her own, formulating the follow-up problems addressed in this paper and obtaining all of the remaining results as presented here, without any AI assistance. The paper itself was written entirely by the author.

\bibliographystyle{alphaurl}
\bibliography{refs}
\end{document}